\documentclass[aps,reprint,twocolumn]{revtex4-2}
\usepackage{amssymb}
\usepackage{graphicx}
\usepackage{amsmath}
\usepackage{epsfig}
\usepackage[latin9]{inputenc}
\usepackage{array}
\usepackage{multirow}
\usepackage{color}
\usepackage{esint}
\usepackage{bm}
\usepackage{textcomp}
\usepackage{bbm}
\usepackage{epstopdf}
\usepackage{mathtools}
\usepackage{soul}
\usepackage[dvipsnames]{xcolor}
\usepackage{tikz}
\usepackage{tabularx}
\usepackage{float}
\usepackage[bookmarks=true,pdftex,colorlinks=true,urlcolor=blue,linkcolor=black,citecolor=blue,breaklinks=true,hypertexnames=false]{hyperref}
\usepackage{multibib}
\usepackage{physics}
\usepackage{makecell}
\usepackage{booktabs}

\begin{document}

\title{Photon-scattering suppression in fast multi-atom tweezer imaging}

\author{Ligeng Yu$^{1}$, Chen Xu$^{2}$, Yufei Wang$^{1}$, Jingjie Zhou$^{1}$, Peng Zhang$^{2}$, and Bo Song$^{1,3,4}$}
\email{bsong@pku.edu.cn}

\affiliation{$^{1}$State Key Laboratory for Mesoscopic Physics and Frontiers Science Center for Nano-optoelectronics, School of Physics, Peking University, Beijing 100871, China}

\affiliation{$^{2}$School of Physics, Renmin University of China, Beijing 100872, China}

\affiliation{$^{3}$Peking University Yangtze Delta Institute of Optoelectronics, Nantong, China}

\affiliation{$^{4}$Collaborative Innovation Center of Extreme Optics, Shanxi University, Taiyuan, China}

\begin{abstract}
 
Fast imaging is essential for probing quantum many-body dynamics and enabling rapid readout in neutral-atom quantum computing. Recent advances have pushed fluorescence imaging times into the microsecond regime by exploiting the high scattering rates of alkaline-earth and lanthanide atoms such as Sr, Er and Yb atoms, and also opened up new possibilities for the direct detection of multiple atoms. Here, we study the photon scattering of multiple atoms on the microsecond timescale and observe the suppression of photon scattering during fast imaging of a dense Bose-Einstein condensate containing approximately 3,000 atoms, with a peak density of $10^{16}\,\mathrm{cm}^{-3}$, confined in a micron-sized optical tweezer. Under such dense conditions, the suppression increases with the phase-space density and is mitigated at higher probe intensities. It arises from the interplay of collective spontaneous emission and dipole--dipole interactions. Our findings establish fast imaging as a powerful tool for rapid and precise measurements of multi-atom quantum states.

\end{abstract}

\maketitle

\section{Introduction}

Fluorescence imaging of cold atoms is a key technique for quantum simulation and computing in optical lattices and tweezer arrays~\cite{gross2021quantum,kaufman2021quantum}.
Recent advances have accelerated fluorescence imaging to the microsecond regime, enabling much faster readout~\cite{scholl2023erasure,ma2023high,su2023dipolar,su2025fast,muzi2025microsecond,yoku2026mini,zeng2026fast}. This development exploits the high photon-scattering rates of Sr, Er and Yb atoms, reducing the imaging exposure time by three to four orders of magnitude compared with conventional fluorescence imaging~\cite{Bakr2009microscope,sherson2010single}. 
Moreover, fast imaging provides a direct method of multiple particles per site, overcoming the indirect detection using the parity measurement based on light-assisted collisions~\cite{su2025fast,muzi2025microsecond}. However, photon scattering can be significantly modified by interatomic interactions and collective scattering, particularly in ultracold atomic gases~\cite{Pellegrino2014,bromley2016collective,ferioli2023non,Lu2023Bosonic,Konstantinou2026Suppression,wang2026observing,Agarwal2024,ott2013cooperative}.

Here, we investigate photon scattering during fast imaging of a dense Yb Bose-Einstein condensate (BEC) containing approximately 3,000 atoms confined in a micron-scale optical tweezer, with a peak density of approximately $10^{16}\,\mathrm{cm}^{-3}$. Notably, quantum coherence is maintained in optical tweezer traps, consistent with previous demonstrations~\cite{gosar2022preparation, ferioli2021storage}. We employ photon association to prepare different atom numbers in the optical tweezer. The condensate is illuminated with an intense, resonant light pulse on the microsecond timescale, driving the $^{1}S_{0}$-${}^{1}P_{1}$ transition of Yb atoms. 

We observe suppression of fluorescence photon scattering during fast imaging, clearly manifested by a decrease in the number of detected photons per atom with increasing atom number in the optical tweezer. We further prepare atomic ensembles with different condensate fractions by varying the tweezer power and characterize their corresponding fluorescence responses. We find that the suppression becomes increasingly pronounced with increasing the phase-space density in dense gases.

Furthermore, we investigate the dependence on imaging intensity and find that higher probe intensity mitigates the suppression of photon scattering. We use two complementary theoretical approaches based on a master equation incorporating dipole--dipole interactions and collective spontaneous emission to explain the observed suppression and its mitigation. Finally, the atom number is reconstructed using the developed nonlinear calibration model and agrees well with the measurements obtained from time-of-flight (TOF) imaging, where the atomic cloud expands into the dilute regime.
We highlight the necessity of accounting for nonlinear calibration in fast fluorescence imaging of multiple atoms in optical tweezers and lattices. Our findings establish fast fluorescence imaging as a powerful tool for probing many-body dynamics and collective photon-scattering phenomena, while opening new opportunities for precision measurements of tweezer-trapped atomic ensembles and superatoms~\cite{ebert2015coherence,zeiher2015microscopic,wang2020preparation}.

\section{Dense BEC in optical tweezers}\label{sec:setup}
Our experiment starts with loading ultracold $^{174}\mathrm{Yb}$ atoms into an optical tweezer with a beam waist of approximately $1.2\,\mu\mathrm{m}$ at a wavelength of $532\,\mathrm{nm}$. The atoms are first cooled and trapped in a two-color magneto-optical trap, then transported to the science chamber, where they are further cooled down and loaded into the optical tweezer~\cite{li2025two, tao2026optical,supp}. 

We probe the atoms using a $3\,\mu\mathrm{s}$ pulse of resonant $399\,\mathrm{nm}$ light, driving the ${}^{1}S_{0}\rightarrow{}^{1}P_{1}$ transition. The electronic ground state of $^{174}\mathrm{Yb}$ atoms has zero electronic angular momentum, and the nucleus has zero nuclear spin. This offers a clean platform for studying light scattering, free from complications associated with internal states and spin-exchange collisions. We also verified the linear response of the fluorescence signal, observing a linear increase in the detected photoelectrons with exposure time for durations up to $10\,\mu\mathrm{s}$ and the minimum pulse duration can be shortened to $1\,\mu\mathrm{s}$. 

\begin{figure}[t]
  \centering
  \includegraphics[width=\columnwidth]{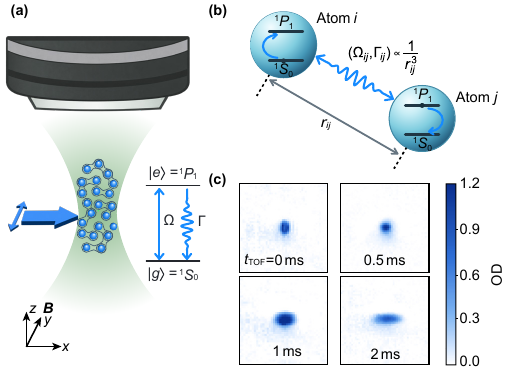}
  \caption{\textbf{Dense BEC confined in an optical tweezer.} \textbf{(a)} Atoms are confined in a micron-scale optical tweezer (green) and illuminated along the $x$ axis by a resonant light of the ${}^{1}S_{0}\rightarrow{}^{1}P_{1}$ $\pi$ transition (blue arrow). Fluorescence is collected through an objective lens with a numerical aperture of 0.65. The fluorescence strength is determined not only by the single-atom Rabi frequency $\Omega$ and decay rate $\Gamma$, but also by interatomic interactions mediated by neighboring atoms. \textbf{(b)} The coherent dipole--dipole coupling $\Omega_{ij}$ mediates excitation exchange between the pair states $|{}^{1}P_{1},{}^{1}S_{0}\rangle$ and $|{}^{1}S_{0},{}^{1}P_{1}\rangle$, while the collective damping coefficient $\Gamma_{ij}$ denotes correlated spontaneous emission through the shared electromagnetic vacuum. \textbf{(c)} The trapped ultracold atomic cloud is also detected by absorption imaging along the $x$ direction, both in situ and after TOF expansion. The inversion of the cloud aspect ratio after expansion shows the anisotropic expansion of the BEC.}
\label{fig:setup}
\end{figure}

Fluorescence is collected along the $z$ axis using an objective lens with a numerical aperture of $0.65$ and detected with an EMCCD camera (Andor iXon Ultra 888). The probe beam is horizontally linearly polarized along $y$ axis, parallel to the applied magnetic field, thereby driving the $\pi$ transition in Fig.~\ref{fig:setup}(a). A magnetic field of $B=3\,\mathrm{G}$ is applied during imaging to have the quantization axis along the $y$ direction. The induced atomic dipoles oscillate perpendicular to the collection axis, maximizing the collection efficiency~\cite{su2025fast}. Owing to the broad linewidth, sufficient fluorescence photons can be collected within a short exposure time without simultaneous cooling~\cite{miranda2017site}. The short exposure also minimizes atomic motion, preventing atoms from moving out of the imaging field of view. However, the collected photons are affected by the atomic density and probe intensity. We consider cooperative radiative couplings between atoms, including coherent dipole--dipole interactions $\Omega_{ij}$ and collective spontaneous emission $\Gamma_{ij}$ in Fig.~\ref{fig:setup}(b). Both couplings scale inversely with the cube of the interatomic separation $r_{ij}^{-3}$ in the near field, where $r_{ij}$ is the spacing between atoms $i$ and $j$. They originate from the coupling of the atoms to a common multimode electromagnetic vacuum field.

We prepare atomic ensembles with different temperatures and condensate fractions by varying the tweezer power. For instance, in the tweezer power of $0.26\,\mathrm{mW}$ and trap frequencies $(\omega_x,\omega_y,\omega_z)=2\pi\times(4.5, 5.9, 0.33)\,\mathrm{kHz}$, an atomic ensemble containing 2600 atoms with a condensate fraction of $N_0/N=84\%$ and a temperature $T=0.69\,\mathrm{\mu K}$. Absorption images are taken in the $yz$ plane and reveal an inversion of the cloud aspect ratio during TOF expansion, consistent with the anisotropic expansion characteristic of the BEC in Fig.~\ref{fig:setup}(c). 

We further implement the photoassociation (PA)~\cite{tojo2006high} after tweezer loading to prepare ensembles with different atom numbers. The PA beam is red-detuned by
$193\,\mathrm{MHz}$ from the ${}^{1}S_{0}\rightarrow{}^{3}P_{1}$ transition and has a power
of $2.2\,\mathrm{mW}$ and a waist of $500\,\mu\mathrm{m}$ at the atoms. Notably, the tweezer wavelength of $532\,\rm{nm}$ is close to the magic wavelength for the $^1S_0\rightarrow{}^3P_1$ transition in our setup, thereby largely suppressing the differential light shift during the PA in the tweezer trap~\cite{yamamoto2016microscope}. Following the PA, we hold the atoms in the optical tweezer for $5\,\mathrm{ms}$, allowing the photoassociated atoms to escape and the remaining atoms to rethermalize~\cite{supp}. 

Theoretically, we simulate the collected fluorescence with two approaches, the first-order mean-field theory (Atom MF) and Moving--Average Cluster Expansion Plus Mean Field (Cluster MF). Both methods treat interatomic correlations approximately, with Atom MF employing
the cruder approximation. Atom MF neglects connected correlations between different atoms,
whereas Cluster MF retains correlations within selected atomic clusters while treating their
coupling to the remaining atoms at the mean-field level.

\section{Suppression of Photon Scattering}

\begin{figure}[t]
  \centering
  \includegraphics[width=\columnwidth]{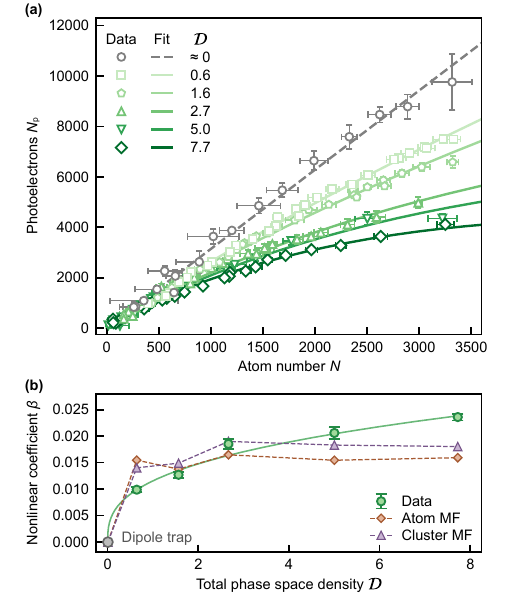}
  \caption{\textbf{Suppression of photon scattering in dense coherent atomic gases.} \textbf{(a)} In contrast to imaging of dilute atomic gas in a dipole trap (gray circles), the number of collected photoelectrons per atom in confined optical tweezer (green) decreases with increasing the atom number. Dashed and solid lines are linear and nonlinear fits, respectively. Error bars denote one standard error of the mean (s.e.m.). \textbf{(b)} Nonlinear coefficient $\beta$ increases with the initial total phase-space density $\mathcal{D}$ in dense gases. Green circles show the values extracted from fits to the experimental data. The gray circle represents the dilute thermal-gas reference. Error bars denote one standard deviation (s.d.). Brown diamonds and purple triangles show the nonlinear coefficients $\beta$ extracted by fitting the fluorescence curves calculated using Atom MF and Cluster MF, respectively. The solid green curve shows a power-law fit to the data. 
  \label{fig:psd}}
\end{figure}

Figure~\ref{fig:psd} shows the pronounced suppression of photon scattering in dense atomic clouds confined in optical tweezers. We prepare a dilute thermal gas as a reference by loading atoms into a crossed optical dipole trap formed by two orthogonally intersecting $1064\,\mathrm{nm}$ beams in the horizontal $xy$ plane. Each beam has a waist of $80\,\mu\mathrm{m}$ and a power of $0.9\,\mathrm{W}$. The temperature of the thermal gas is $0.2\,\mathrm{\mu K}$ and the peak density is less than $3\times 10^{11}\,\mathrm{cm}^{-3}$, ensuring that the atoms remain in the dilute regime. For the dilute thermal gas, the fluorescence signal depends linearly on the atom number, with a fitted slope of $3.14(5)$ in Fig.~\ref{fig:psd}(a). This linear response is consistent with independent, incoherent photon scattering by the atoms. In contrast, for dense clouds in the optical tweezer, the detected photoelectrons per atom decreases with increasing $N$ in the dense regime. 

The suppression is quantified by fitting the detected photoelectron number $N_\mathrm{p}$ as a function of atom number $N$ and the probe intensity using the phenomenological model,
\begin{equation}
N_\mathrm{p} = \alpha(\frac{s}{1+s}N - \beta N^{1.4}).
\label{eq:fitmodel}
\end{equation}
Here, $\alpha$ is the asymptotic number of detected photoelectrons per atom in the high-intensity limit, determined by the single-atom scattering rate, the exposure time, and the overall detection efficiency of the imaging system. $s=I/I_{\mathrm{sat}}$ is the saturation parameter, the ratio between the imaging intensity $I$ and
the saturation intensity $I_{\mathrm{sat}}=\pi hc\Gamma/(3\lambda^3)
=59.7\,\mathrm{mW\,cm^{-2}}$.
Here, $h$ is the Planck constant,
$c$ is the speed of light in vacuum,
$\Gamma$ is the spontaneous decay rate of the
${}^{1}P_{1}$ state, and $\lambda$ is the imaging wavelength. We have a phenomenological analysis of this equation~\cite{supp}. For resonant excitation, the single-atom photon-scattering rate is proportional to $s/(1+s)$. We extract the coefficient $\alpha=3.21(5)$ from $\alpha s/(1+s)=3.14(5)$ at $s=48$ in the thermal dilute dipole trap case. The actual atom number is determined from side-view absorption images acquired after a time of flight, ensuring that the atomic cloud is sufficiently dilute to avoid photon-scattering suppression~\cite{supp}.

We further investigate the dependence of photon-scattering
suppression on phase-space density using different tweezer
powers to prepare atomic ensembles with different temperatures and condensate fractions in Fig.~\ref{fig:psd}(a). The initial total phase-space density is defined as $\mathcal{D}=N(\hbar\bar{\omega}/k_{\mathrm B}T)^3$,
where $N$ and $T$ are the initial total atom number and
temperature, respectively, and $\bar{\omega}=(\omega_x\omega_y\omega_z)^{1/3}$ is the average trap frequency. The trap frequencies are calibrated by band-modulation spectroscopy. $\hbar$ and $k_{\mathrm B}$ denote the reduced Planck constant and the Boltzmann constant. We perform fluorescence imaging at intensity $I=48I_{\mathrm{sat}}$. We also employ a separate tweezer configuration to test this dependence and obtain a suppression coefficient consistent with that measured in the main configuration~\cite{supp}. We fit the nonlinear coefficient using an empirical power law $\beta=b\mathcal{D}^{\eta}$, where $b$ and $\eta$ are fitting parameters, as shown in the solid green curve in Fig.~\ref{fig:psd}(b).

For comparison between theory with experiment, we extract the corresponding suppression coefficients $\beta$ by fitting Eq. \ref{eq:fitmodel} to the fluorescence calculated using Atom MF (brown) and Cluster MF (purple) in Fig.~\ref{fig:psd}(b). Both approaches capture the observed suppression. The Cluster MF approach, which accounts for multiple atoms, shows better agreement with the experimental results than the Atom MF approach. However, the experimentally observed dependence on the total phase-space density $\mathcal{D}$ is not fully captured by the present calculations. 

Further theoretical investigations beyond the mean-field approaches are needed including considering higher-order correlations of the degenerate gas. Moreover, the atomic momentum distribution and Bose statistics may play important roles in determining the fluorescence response. Momentum-state occupations, bosonic stimulation of photon scattering, and interaction-induced spatial correlations may modify the scattering~\cite{wang2026observing, Lu2023Bosonic,Konstantinou2026Suppression}. 

\section{Fluorescence dependence on imaging intensity}
\begin{figure}[t]
    \centering
    \includegraphics[width=\columnwidth]{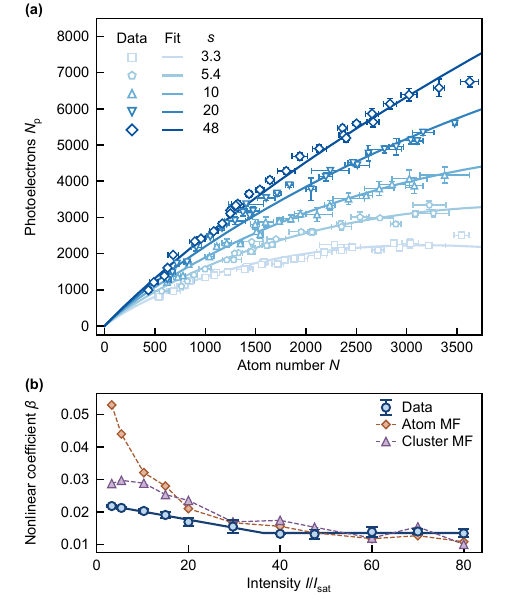}
    \caption{\textbf{Dependence of fluorescence on imaging intensity.} \textbf{(a)} Photoelectrons $N_\mathrm{p}$ versus atom number $N$ for different imaging intensities $I=sI_{\rm sat}$. Experimental data are fitted with the nonlinear model in Eq.~\eqref{eq:fitmodel} (solid lines). Error bars denote 1 s.e.m. The suppression of the fluorescence signal mitigated as the imaging intensity increases. \textbf{(b)} Nonlinear coefficient $\beta$ as a function of $s$. The nonlinear coefficient $\beta$ decreases with increasing the intensity and eventually become saturated. Error bars denote 1 s.d. The solid lines represent piecewise fits to the data. The overall trend is consistent with the theoretical simulations based on the Atom MF (brown) and Cluster MF (purple) approaches.}
    \label{fig:intensity}
\end{figure}

We further investigate the dependence of photon suppression on the imaging intensity. Figure~\ref{fig:intensity} shows the detected photoelectron number $N_{\mathrm p}$ as a function of the atom number $N$ for different saturation parameters $s$. The tweezer is prepared with power of $1.4\,\mathrm{mW}$ and the data are fitted using Eq.~\eqref{eq:fitmodel} (solid lines). For each saturation parameter $s$, we extract the coefficient $\beta$ by fitting the experimental data~\cite{supp}. The extracted nonlinear coefficient $\beta$ decreases with increasing the probe intensity and eventually becomes saturated, as shown in Fig.~\ref{fig:intensity}(b). 

For comparison, we also extract $\beta$ by fitting the fluorescence curves calculated using Atom MF and Cluster MF~\cite{supp}. Figure~\ref{fig:intensity}(b) also shows the values of $\beta$ extracted from the theoretical results. Both simulations capture the overall decrease in $\beta$ with increasing saturation parameter $s$. At low imaging intensities, however, they overestimate the measured suppression, with Cluster MF yielding substantially better agreement than Atom MF. 

Overall, the suppression of photon scattering is mitigated by increasing the probe intensity. However, this mitigation eventually saturates the doubly excited pair state $|ee\rangle$ to nearby molecular states with Rydberg character at short interatomic separations~\cite{legrand2026revealing}. These additional molecular channels are not included in the present theoretical model. Such coupling could introduce additional decay pathways and thereby contribute to the residual fluorescence suppression at high imaging intensities. It also opens up new opportunities to explore the formation and collision dynamics of Rydberg molecules in our system \cite{desalvo2015ultralong,whalen2017lifetimes}.

\section{Reconstruction of Atom Number}

\begin{figure}[!tbp]
    \centering
    \includegraphics[width=\columnwidth]{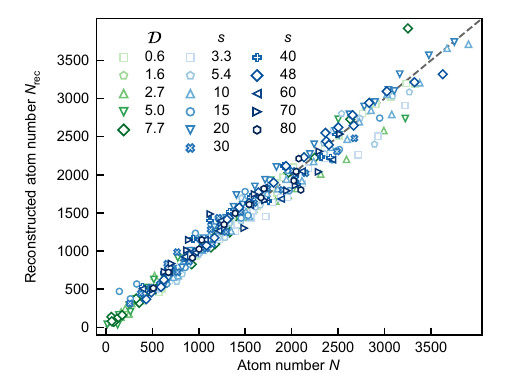}
    \caption{\label{fig:reconstruction}
    \textbf{Reconstructed atom number with nonlinear calibration.} The atom number $N_{\mathrm{rec}}$ reconstructed from the fluorescence number $N_{\mathrm{p}}$ using the nonlinear calibration model, is consistent with the actual atom number $N$. Green and blue symbols correspond to data at different phase-space densities and imaging intensities, respectively. Almost all data points collapse onto the $N_{\mathrm{rec}}=N$ line (dashed line), and the median deviation remains below $5\%$.}
\end{figure}

We further reconstruct the atom number from the fluorescence number $N_{\mathrm{p}}$ using the nonlinear calibration Eq.~\eqref{eq:fitmodel}. For a given phase-space density $\mathcal{D}$ or imaging saturation parameter $s$, we first determine the nonlinear coefficient $\beta$ from the corresponding fits (solid lines) in Figs.~\ref{fig:psd}(b) and~\ref{fig:intensity}(b).

Figure~\ref{fig:reconstruction} shows the reconstructed atom number $N_{\mathrm{rec}}$, in good agreement with the actual atom number $N$, measured from side-view absorption images after TOF, over a wide range of phase-space densities and imaging intensities, as indicated by the dashed line.
We benchmark the calibration against high-density cases and find that, for large atom numbers $N \geq 1000$, the median deviation remains below $5\%$.
Our nonlinear calibration enables accurate quantitative determination of the atom number from fast fluorescence imaging of dense atomic ensembles.

We are aware of recent studies on light scattering from
tightly confined atom pairs at high densities comparable to those in our experiment~\cite{lu2026strong,lin2026dipolar,biagioni2026light}. These studies also demonstrate that, at short interatomic separations, the fluorescence from an atom pair can deviate from that of independently scattering atoms, offering a platform for exploring collective radiative phenomena, such as superradiance and subradiance.

\section{Conclusion}
We investigate photon-scattering suppression in dense ${}^{174}\mathrm{Yb}$ BEC confined in a micron-sized optical tweezer using fluorescence imaging with exposure times on the $\mu\mathrm{s}$ scale. For such high atomic densities, the suppression increases with the phase-space density and mitigates with increasing imaging intensity. 

Our results establish a method for atom-number reconstruction in dense atomic gases and show the necessity of accounting for collective photon-scattering effects in fast imaging. Our findings are in qualitative agreement with our theoretical simulations based on the atom mean-field and cluster mean-field approaches. The remaining discrepancies between experiment and theory suggest the presence of additional many-body effects that warrant further investigation, opening new avenues for exploring light-matter interactions in tweezer-trapped atomic ensembles and superatoms~\cite{ebert2015coherence,zeiher2015microscopic,wang2020preparation}.

Finally, our setup also provides tunable densities in a tightly confined BEC, enabling access to short and controllable interatomic separations. This capability opens opportunities for exploring collective light scattering from strongly correlated atomic ensembles and Rydberg molecular states~\cite{lu2026strong,lin2026dipolar,biagioni2026light,legrand2026revealing}.

\section*{Acknowledgments}
We thank Dajun Wang and Yu Chen for fruitful discussions. This work was supported by the Quantum Science and Technology-National Science and Technology Major Project (2024ZD0301800, 2023ZD0300700), the Beijing Natural Science Foundation (Z240007), the National Natural Science Foundation of China (12374242), the National Key Research and Development Program of China (2022YFA1405300), Scientific Research Innovation Capability Support Project for Young Faculty (ZY2025014) and SRAFS. C. Xu acknowledges support from the Outstanding Innovative Talents Cultivation Funded Programs 2027 of Renmin University of China.

\section*{Data Availability}

The data presented in this work are available on the Peking University Open
Research Data Platform.

\bibliography{QGM.bib}

\begin{thebibliography}{37}
\bibitem [{foo()}]{footnote1}%
  \BibitemOpen
  \href@noop {} {}\bibinfo {note} {Specifically, the atomic density is modeled as $n(\mathbf r)=n_{\rm th}(\mathbf r)+n_{\rm c}(\mathbf r)$, where $n_{\rm th}(\mathbf r)$ and $n_{\rm c}(\mathbf r)$ denote the thermal and condensate densities, respectively. These are given by $n_{\rm th}(\mathbf r) =\frac{N_{\rm th}} {(2\pi)^{3/2}\sigma_x\sigma_y\sigma_z} \exp\left[ -\frac{x^2}{2\sigma_x^2} -\frac{y^2}{2\sigma_y^2} -\frac{z^2}{2\sigma_z^2} \right]$ and $n_{\rm c}(\mathbf r) =\frac{15N_{\rm c}}{8\pi R_xR_yR_z} \max\left\{ 1-\frac{x^2}{R_x^2} -\frac{y^2}{R_y^2} -\frac{z^2}{R_z^2},\,0 \right\}$. Within the ideal-gas approximation, $N_{\rm c}=N[1-(T/T_{\rm c})^3]$ for $T<T_{\rm c}$ and $N_{\rm c}=0$ for $T\geq T_{\rm c}$, where $T_{\rm c}$ is the critical temperature for Bose--Einstein condensation. The thermal atom number is $N_{\rm th}=N-N_{\rm c}$. The thermal widths are $\sigma_\alpha=\sqrt{k_{\rm B}T/(m\omega_\alpha^2)}$, and the Thomas--Fermi radii are $R_\alpha=\sqrt{2\mu/(m\omega_\alpha^2)}$, with
  $\alpha=x,y,z$ and $m$ the atomic mass. The chemical potential is $\mu=\frac{\hbar\bar\omega}{2} \left(15N_{\rm c}a_s/a_{\rm ho}\right)^{2/5}$, where $\bar\omega=(\omega_x\omega_y\omega_z)^{1/3}$, $a_{\rm ho}=\sqrt{\hbar/(m\bar\omega)}$, and $a_s$ is the $s$-wave scattering length.}\BibitemShut {Stop}%
\end{thebibliography}

\onecolumngrid

\section*{Supplemental Material}
\setcounter{equation}{0}
\setcounter{figure}{0}
\setcounter{section}{0}
\renewcommand{\thefigure}{S\arabic{figure}}
\renewcommand{\theequation}{S\arabic{equation}}
\renewcommand{\theHfigure}{S\thefigure}
\section{Experimental details}
\subsection{Experimental sequence}
\begin{figure}[t]
  \centering
  \includegraphics[width=0.5\columnwidth]{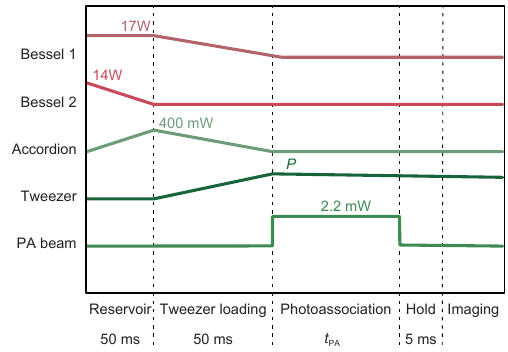}
  \caption{
   \textbf{Experimental sequence.} Powers of the two Bessel beams, accordion lattice, tweezer and photoassociation beam are shown for different stages of the experiment. 
  }
  \label{fig:sequence}
\end{figure}

Cold atoms in the dipole trap are transferred from the MOT chamber to the glass cell and transported using a moving optical lattice formed by two Bessel beams, Bessel 1 and Bessel 2~\cite{tao2026optical}. The powers of Bessel 1 and Bessel 2 are $17\,\mathrm{W}$ and $14\,\mathrm{W}$. Figure~\ref{fig:sequence} shows the experimental sequence starting at the end of transport. Over the first $50\,\mathrm{ms}$, Bessel 2 is ramped down to zero while a $532\,\mathrm{nm}$ accordion lattice with a spacing of $5\,\mu\mathrm{m}$ is ramped up to $400\,\mathrm{mW}$. Together with Bessel 1, the accordion lattice forms a crossed trap, providing additional confinement along the transport direction, where confinement from a single Bessel beam is weak. Atoms are subsequently transferred from the crossed trap into a $532\,\mathrm{nm}$ optical tweezer by ramping down Bessel 1 and the accordion lattice while simultaneously ramping up the tweezer power to $P$ in $50\,\mathrm{ms}$. 
After loading, a photoassociation (PA) beam is implemented for a duration $t_{\mathrm{PA}}$ to control the atom number in the tweezer. The atoms are then held in the tweezer for an additional $5\,\mathrm{ms}$ to allow energetic collision products to escape. For fluorescence imaging, the trapped atoms are illuminated with $399\,\mathrm{nm}$ light and the resulting fluorescence is collected. The atom number is measured by absorption imaging after time of flight of 0.5-3$\,$ms to avoid the suppression of photon scattering.

\subsection{BEC confined in an optical tweezer}

The BEC is confined in an optical tweezer. We characterize the trap frequencies at the reference power $P_0=0.26\,\mathrm{mW}$ using band-modulation spectroscopy and obtain $(\omega_x,\omega_y,\omega_z) =2\pi\times(4.5,\,5.9,\,0.33)\,\mathrm{kHz}$. The trap frequencies at other powers can be estimated by $\omega_i(P)=\omega_i(P_0)\sqrt{P/P_0}$ ($i=x,y,z$).
We use tweezer powers of $0.26$, $0.54$, $1.40$, and $4.00\,\mathrm{mW}$ to prepare atomic ensembles with different temperatures and condensate fractions in Fig.~\ref{fig:psd} in the main text. The corresponding initial total phase-space densities are $\mathcal{D}=7.7$, $2.7$, $1.6$, and $0.6$, respectively. 
We also use a separate tweezer configuration at $0.22\,\mathrm{mW}$, with trap frequencies $(\omega_x,\omega_y,\omega_z) =2\pi\times(3.6,\,6.2,\,0.36)\,\mathrm{kHz}$. The corresponding phase--space density is $\mathcal{D}=5.0$.

\begin{figure}[htbp]
    \centering
    \includegraphics[width=0.5\columnwidth]{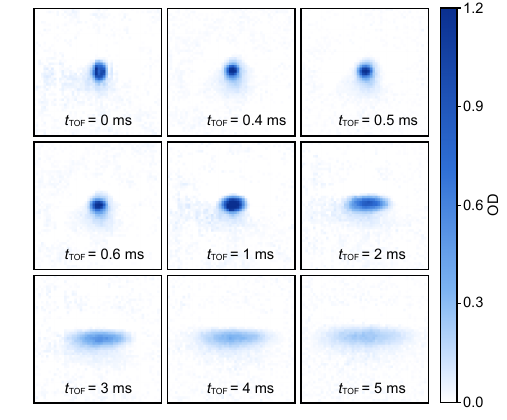}
    \caption{\textbf{Time-of-flight (TOF) absorption images.} The images show the expansion of the atomic cloud with a tweezer power 0.26\,mW at TOF durations ranging from $t_{\text{TOF}}$ = 0 to $5$\,ms. The optical density (OD) is indicated by the color bar on the right.}
    \label{fig:longTOF}
\end{figure}

Figure~\ref{fig:longTOF} shows time-of-flight (TOF) absorption imaging of atomic ensembles confined in the tweezer at densities of approximately $10^{16}\,\mathrm{cm}^{-3}$. The observed inversion of the cloud aspect ratio during expansion is consistent with the characteristic anisotropic expansion of a coherent Bose--Einstein condensate. 

To extract the temperature and condensate fraction, we fit the absorption images with a bimodal density distribution consisting of a Gaussian thermal component and a projected Thomas--Fermi condensate component. For imaging along the $x$ axis, the column density is
\begin{equation}
    \tilde{n}(y,z)
    =\int n(\mathbf{r})\,dx
    =\tilde{n}_{\rm th}(y,z)+\tilde{n}_{\rm c}(y,z).
\end{equation}
Taking the cloud center as the origin, the two components are:
\begin{equation}
    \tilde{n}_{\rm th}(y,z)
    =\frac{N_{\rm th}}{2\pi\sigma_y\sigma_z}
    \exp\left(
    -\frac{y^2}{2\sigma_y^2}
    -\frac{z^2}{2\sigma_z^2}
    \right)
\end{equation}
and
\begin{equation}
    \tilde{n}_{\rm c}(y,z)
    =\frac{5N_{\rm c}}{2\pi R_yR_z}
    \left[
    \max\left\{
    1-\frac{y^2}{R_y^2}-\frac{z^2}{R_z^2},\,0
    \right\}
    \right]^{3/2},
\end{equation}
respectively. Here, $N_{\rm th}$ and $N_{\rm c}$ are the
thermal and condensed atom numbers, $\sigma_y$ and
$\sigma_z$ are the root-mean-square widths of the thermal component, and $R_y$ and $R_z$ are the projected
Thomas--Fermi radii. 

The temperature is determined from the expansion of the
thermal component. For ballistic expansion from a harmonic trap, the thermal widths follow
\begin{equation}
    \sigma_\alpha^2(t_{\rm TOF})
    =\frac{k_{\rm B}T}{m}
    \left(\frac{1}{\omega_\alpha^2}+t_{\rm TOF}^2\right),
    \qquad \alpha=y,z,
\end{equation}
where $m$ is the atomic mass and $\omega_\alpha$ is the
corresponding trap frequency. In the long-TOF limit,
this reduces to $T\simeq m\sigma_\alpha^2/(k_{\rm B}t_{\rm TOF}^2)$. Under the ideal Bose gas approximation, we constrain the populations using
\begin{equation}
    \frac{N_{\rm c}}{N}
    =
    \begin{cases}
        1-(T/T_{\rm c})^3, & T<T_{\rm c},\\
        0, & T\geq T_{\rm c},
    \end{cases}
\end{equation}
where $N=N_{\rm th}+N_{\rm c}$ and
\begin{equation}
    T_{\rm c}
    =\frac{\hbar\bar{\omega}}{k_{\rm B}}
    \left[\frac{N}{\zeta(3)}\right]^{1/3}.
\end{equation}
Here, $\bar{\omega}=(\omega_x\omega_y\omega_z)^{1/3}$
and $\zeta$ is the Riemann zeta function.

\subsection{Preparation of different atom numbers by photoassociation}
\label{sec:photoassociation}

Photoassociation (PA) is used to control the atom number after loading atoms into the optical tweezer. The PA beam parameters are the same as those used in the main text: a power of $2.2\,\mathrm{mW}$ and a waist of $500\,\mu\mathrm{m}$ ($1/e^2$ intensity radius), corresponding to a peak intensity of approximately $0.56\,\mathrm{W\,cm^{-2}}$.
\begin{figure*}[t]
  \centering
  \includegraphics[width=\columnwidth]{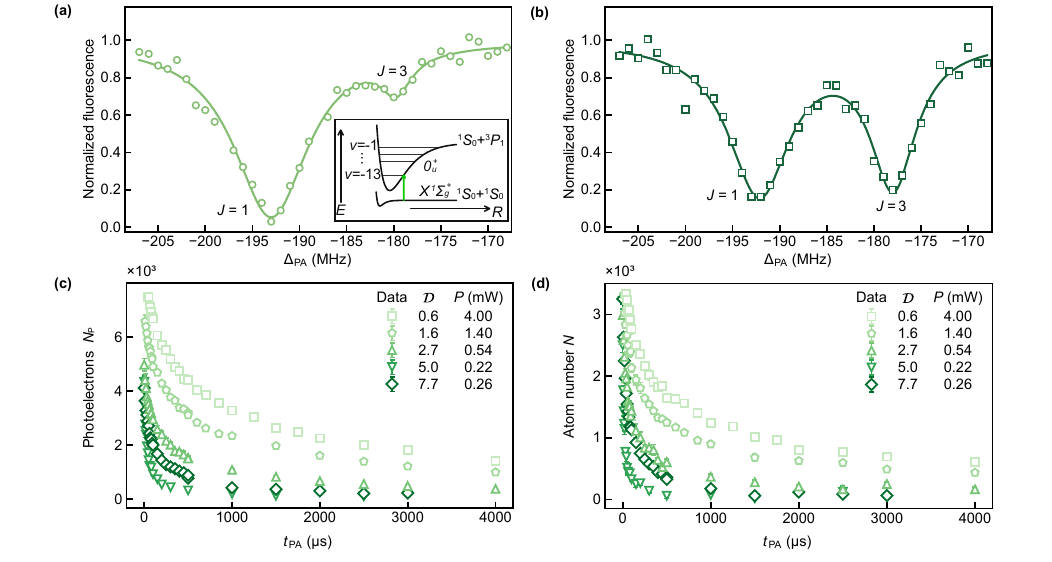}
  \caption{
    \textbf{Photoassociation spectra and control of atom number.}
    \textbf{(a, b)} Normalized fluorescence versus PA detuning relative to the atomic $^1S_0 \to {}^3P_1$ transition. Light-green circles and dark-green squares correspond to tweezer powers of 0.7 and 15\,$\mathrm{mW}$, with PA pulse durations of 1 and 6~ms, respectively, and solid curves show fits with two Lorentzian dips. The two dips correspond, from left to right, to photoassociation resonances from the ${}^{1}S_{0}+{}^{1}S_{0}$ ground-state scattering continuum to the $v=-13$ molecular bound states with $J=1$ and $J=3$,  respectively. The inset in \textbf{(a)} shows the photoassociation in $^{174}\mathrm{Yb}_2$. 556$\,$nm light couples atom pairs in the $^1S_0+{}^1S_0$ ground-state scattering continuum to the $0_u^+$ excited molecular potential correlated with the $^1S_0+{}^3P_1$ asymptote (the green arrow indicates excitation to the $J=1, v=-13$ bound state). \textbf{(c, d)} Fluorescence signals in photoelectron numbers and the corresponding atom number versus PA pulse duration, respectively, measured for different tweezer powers.
  }
  \label{fig:photoassociation}
\end{figure*}
Fig.~\ref{fig:photoassociation}(a) and (b) show the PA spectra measured at tweezer powers of $0.7$ and $15\,\mathrm{mW}$ respectively. The PA light is detuned by $\Delta_{\mathrm{PA}}$ from the atomic $^{1}S_0\rightarrow{}^{3}P_1$ transition. The PA pulse durations are $1\,\mathrm{ms}$ and $6\,\mathrm{ms}$, respectively, with the longer pulse used to compensate for the slower atom loss rate observed in the $15\,\mathrm{mW}$ tweezer. Two angular momentum resonances, labeled $J=1$ and $J=3$. We fit the spectra using a double Lorentzian function. For the $0.7\,\mathrm{mW}$ tweezer, the $J=1$ resonance is centered at $-193.0\pm0.1\,\mathrm{MHz}$ with a full width at half maximum (FWHM) of $9.7\pm0.5\,\mathrm{MHz}$. The $J=3$ resonance is centered at $-179.7\pm0.4\,\mathrm{MHz}$ with a FWHM of
$4.0\pm1.4\,\mathrm{MHz}$. For the $15\,\mathrm{mW}$ tweezer, the corresponding center detunings are $-192.2\pm0.2\,\mathrm{MHz}$ and $-178.0\pm0.1\,\mathrm{MHz}$, with FWHM values of $7.9\pm0.6\,\mathrm{MHz}$ and
$5.8\pm0.6\,\mathrm{MHz}$ for $J=1$ and $J=3$, respectively. The inset of Fig.~\ref{fig:photoassociation}(a) illustrates the molecular potentials associated with the $^{1}S_0+{}^{1}S_0$ and $^{1}S_0+{}^{3}P_1$ asymptotes. The green arrow indicates photoassociation from the $^{1}S_0+{}^{1}S_0$ scattering continuum to the $(J=1,\,v=-13)$ bound state of the $0_u^{+}$ molecular potential~\cite{tojo2006high}.

Fig.~\ref{fig:photoassociation}(c) and (d) present the integrated fluorescence and atom-number data in the main text, respectively. For each tweezer power, samples with different atom numbers are prepared by varying the PA pulse duration
$t_{\mathrm{PA}}$ at a fixed detuning of
$\Delta_{\mathrm{PA}}=-193.0\,\mathrm{MHz}$. Notably, our experimental results show that the phase-space density remains nearly constant across different atom numbers prepared using the photoassociation. Each data point is the average over 3-6 repetitions.

\section{Phenomenological interpretation of  Eq.~(\ref{eq:fitmodel})}
\label{sec:fit-model}

In this section, we present a phenomenological interpretation of Eq.~(\ref{eq:fitmodel}) in the main text. Although this interpretation is not based
on a rigorous microscopic derivation and applies only to the limiting case in which all atoms are condensed,
but it offers an intuitive picture of the physics underlying Eq.~(\ref{eq:fitmodel}),
which was inferred from the experimental measurements.

We assume that among the $N$ atoms, there are $N_2$ non-overlapping atom pairs. Specifically, each pair consists of two atoms and no atom is shared between different pairs. There are also 
$N-2N_2$  unpaired atoms. Furthermore, the interatomic correlation, which is induced by the 
dipole--dipole interaction and collective spontaneous emission, is not negligible only for two atoms within a pair. Consequently, each free atom and pair contribute independently to the detected photoelectrons $N_{\rm p}$, which is proportional to the total fluorescence intensity. Specifically, the contributions of a free atom and a pair of atoms are denoted as $\alpha_1$ and  $\alpha_2$, respectively. Due to the aforementioned inter-atom correlations between atoms in each pair, we have
\begin{eqnarray}
\alpha_2\neq2\alpha_1.
\end{eqnarray}
As a result, the detected photoelectron number is given by
\begin{eqnarray}
N_{\rm p}&=& \alpha_1(N-2N_2)+\alpha_2N_2
\nonumber\\[8pt]
  &=& \alpha_1N-(2\alpha_1-\alpha_2)N_2.
\label{eq:supp-pair-signal}
\end{eqnarray}

Additionally, as mentioned above, we assume that in our system all atoms are condensed. Therefore, the atomic spatial density $n({\bm r})$ satisfies the Thomas--Fermi distribution $n_c({\bm r})$ in \cite{footnote1}, i.e.,
\begin{eqnarray}
n(\mathbf r) =\frac{15N}{8\pi R_xR_yR_z}
  \max\left\{ 1-\frac{x^2}{R_x^2} -\frac{y^2}{R_y^2} -\frac{z^2}{R_z^2},\,0
  \right\}.
  \label{ntf}
  \end{eqnarray}
  Moreover, since the inter-atomic correlation is strong for two atoms with short distance, we further assume the probability $p(\mathbf r)$ for an atom at position $\bm r$ to participate in an effective pair is proportional to the local density $n(\mathbf r)$, i.e.,
\begin{eqnarray}
p(\mathbf r)= s_{\mathrm p}n(\mathbf r).
\end{eqnarray}
Therefore, the total pair number $N_2$ is
\begin{equation}
N_2 = \frac{1}{2}\int n(\mathbf r)p(\mathbf r)\,d^3r
    = \frac{s_{\mathrm p}}{2}\int n^2(\mathbf r)\,d^3r.
\label{eq:supp-pair-number}
\end{equation}
Substituting Eq.~(\ref{ntf}) into Eq.~(\ref{eq:supp-pair-number}), we eventually obtain the pair number $N_2$ for our system, i.e.,
\begin{equation}
N_2 = C_{\mathrm p}N^{7/5},
\label{n2}
\end{equation}
with $C_{\mathrm p}=
\frac{s_{\mathrm p}\hbar\bar\omega}{7g}
\left(\frac{15a_s}{a_{\mathrm{ho}}}\right)^{2/5}.
$
Substituting Eq.~(\ref{n2}) into Eq.~\eqref{eq:supp-pair-signal}, we finally obtain the relation between the detected photoelectrons and the atom number $N$:
\begin{equation}
N_{\rm p}=\tilde{\alpha} N-\tilde{\beta} N^{1.4},
\label{IN}
\end{equation}
where $\tilde{\alpha}=\alpha_1,$ and $\tilde{\beta}=(2\alpha_1-\alpha_2)C_{\mathrm p}.$
For resonant excitation, we write $\tilde{\alpha}=\alpha s/(1+s)$, where $\alpha$ is the
single-atom signal in the high-intensity limit. Defining the normalized suppression coefficient
$\beta=\tilde{\beta}/\alpha$, we obtain
\begin{equation}
    N_{\rm p}=\alpha
    (\frac{s}{1+s}N-\beta N^{1.4}).
    \label{eq:modeltheory}
\end{equation}
Clearly, Eq.~(\ref{eq:modeltheory})
has the same form as
Eq.~(\ref{eq:fitmodel}) in our main text.

\section{The dependence of the probe light}
\subsection{Exposure time}
\label{sec:fluorescence-linearity}

\begin{figure}[t]
  \centering
  \includegraphics[width=0.5\columnwidth]{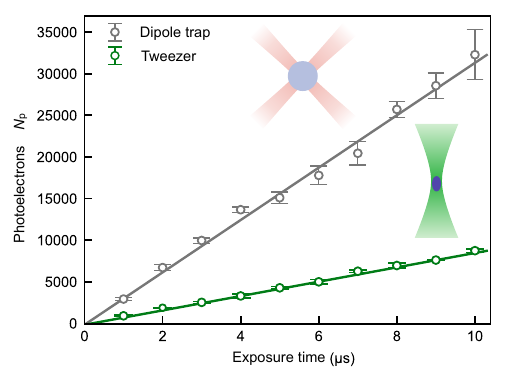}
  \caption{
   \textbf{Linearity of the fluorescence signal with exposure time.}
   Photoelectron number $N_\mathrm{p}$ versus the exposure time measured in a dipole trap (gray open circles) and in an optical tweezer at a power of 0.26$\,$mW (green open circles). The gray and green solid lines represent linear fits to the dipole trap and tweezer data, respectively. The imaging intensity is set to $I=48I_{\mathrm{sat}}$ for both measurements. The solid line is a linear fit to the data.
  }
  \label{fig:linearwithtime}
\end{figure}

We examine the dependence of the detected fluorescence on the exposure time for dilute thermal atoms in a dipole trap
and for dense BEC confined in an optical tweezer with a power of $0.26\,\mathrm{mW}$. The imaging intensity is fixed at $I=48I_{\mathrm{sat}}$. As shown in Fig.~\ref{fig:linearwithtime}, the fluorescence
signal increases linearly with exposure time up to
$10\,\mu\mathrm{s}$ under both conditions. 

\subsection{Probe Intensities}

\begin{figure*}[h]
  \centering
  \includegraphics[width=\columnwidth]{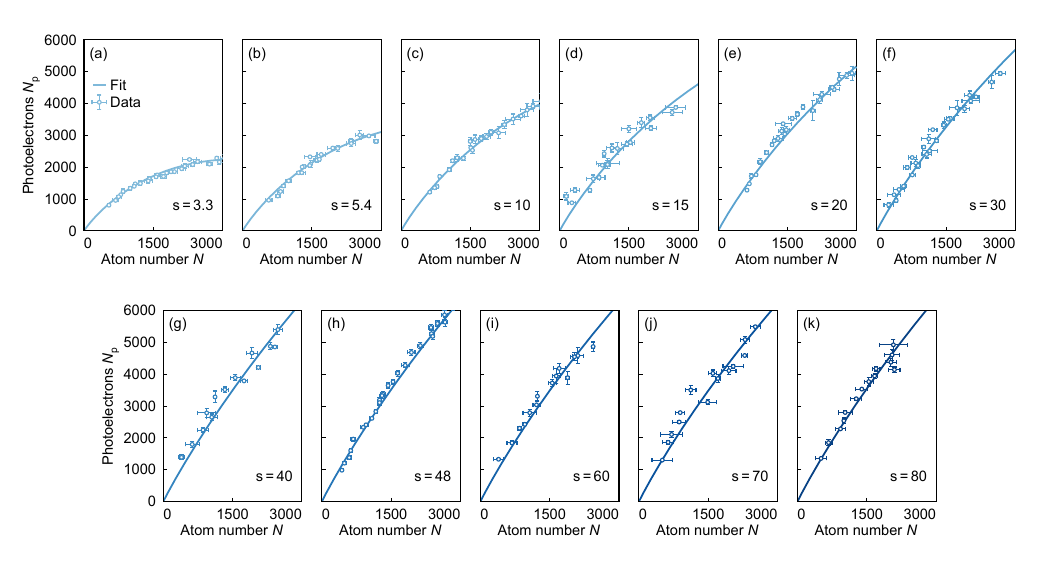}
  \caption{
    \textbf{All fluorescence data used to extract the
    intensity-dependent fitting coefficient $\beta$ shown in Fig.~\ref{fig:intensity}b}. Each panel shows the detected photoelectron number $N_\mathrm{p}$ as a function of the atom number $N$ for different imaging saturation parameter $s$. The solid lines are nonlinear fits.
  }
  \label{fig:otherimagedependence}
\end{figure*}

Fig.~\ref{fig:otherimagedependence} presents the measured fluorescence and atom number for all investigated imaging intensities. The detected photoelectron number is fitted using $N_\mathrm{p} = \alpha(\frac{s}{1+s}N - \beta N^{1.4})$. 

\section{Theoretical method and simulation}
\subsection{Atomic Master Equation and Fluorescence Intensity}

In this subsection, we introduce the relation between the fluorescence intensity and the steady-state solution of atomic master equation. In the following two subsections we show two approaches we used for the calculation of the experimentally observed fluorescence intensity, which are all based on this relation. The methods presented in this section are based on a two-level model that includes only two electronic states of each atom: the ${}^{1}S_0$ ground state ($|g\rangle$) and the $m=0$ sublevel of the ${}^{1}P_1$ excited state ($|e\rangle$). Here, $m$ denotes the magnetic quantum number of the electronic angular momentum, with the quantization axis defined by the polarization direction of the imaging beam. These two states are directly coupled by the imaging laser. However, interatomic dipole--dipole interactions and collective spontaneous emission can also involve the $m=\pm1$ sublevels of the ${}^{1}P_1$ manifold. We have repeated the calculations including all four states and found close quantitative agreement with the results obtained using the two-level model.

In the experiment, the time scale for applying the driving laser
and detecting fluorescence are on the microsecond timescale. Since atomic motion can be neglected on this time scale, we model the system as an ensemble of $N$ two-level atoms at fixed positions. Specifically, we denote the ground and excited internal states
of atom $i$ ($i=1,2,...,N$) by $\ket{g}_{i}$ and
$\ket{e}_{i}$, respectively, and its position
by ${\bm r}_{i}$.
In the rotating frame, the density matrix $\hat{\rho}$
of these $N$ atoms evolves according to ($\hbar=1$) 
\begin{eqnarray}
	\frac{d\hat{\rho}}{dt}=-i\sum_{j=1}^{N}\left[\hat{H}^{(j)},\hat{\rho}\right]-i\sum_{i\neq j}\left[\hat{H}^{(ij)},\hat{\rho}\right]+\sum_{j=1}^{N}\hat{\mathcal{L}}^{(j)}\left[\hat{\rho}\right]+\sum_{i\neq j}\hat{\mathcal{L}}^{(ij)}\left[\hat{\rho}\right].\label{eq:master_equation}
\end{eqnarray}
Here, $\hat{H}^{(j)}$ ($j=1,...,N$) is the single-atom Hamiltonian
of atom $j$, and $\hat{H}^{(ij)}$ ($i,j=1,...,N$) describes the dipole--dipole
interaction between atoms $i$ and $j$, induced by their
coupling to the multimode background electromagnetic vacuum
field. Specifically, we have 
\begin{equation}
	\hat{H}^{(j)}=\frac{\Omega_{R}}{2}\left[\hat{\sigma}_{+}^{(j)}e^{i{\bm k}_{0}\cdot{\bm r}_{j}}+\hat{\sigma}_{-}^{(j)}e^{-i{\bm k}_{0}\cdot{\bm r}_{j}}\right],\label{eq:single_particle_Hamiltonian}
\end{equation}
and 
\begin{equation}
	\hat{H}^{(ij)}=\frac{{\Omega_{ij}}}{2}\left[\hat{\sigma}_{+}^{(i)}\hat{\sigma}_{-}^{(j)}+\hat{\sigma}_{+}^{(j)}\hat{\sigma}_{-}^{(i)}\right],\label{eq:interaction_Hamiltonian}
\end{equation}
where $\hat{\sigma}_{+}^{(i)}=\ket{e}_{i}\!\bra{g}$, $\hat{\sigma}_{-}^{(i)}=\ket{g}_{i}\!\bra{e}$,
and $\hat{\sigma}_{z}^{(i)}=\ket{e}_{i}\!\bra{e}-\ket{g}_{i}\!\bra{g}$
are the single-atom Pauli operators of atom $i$, $\Omega_{R}$ is
the Rabi frequency of the driving beam, and ${{\bm k}}_{0}=k_{0}{\bf e}_{x}$
is its wave vector. In addition, $\Omega_{ij}$ is the dipole--dipole
interaction strength between atoms $i$ and $j$, given by 
\begin{equation}
	{\Omega_{ij}}=\frac{3\Gamma}{4}\left\{ -\left[1-({\bf e}_{y}\cdot\hat{{\bm r}}_{ij})^{2}\right]\frac{\cos(k_{0}r_{ij})}{(k_{0}r_{ij})}+\left[1-3({\bf e}_{y}\cdot\hat{{\bm r}}_{ij})^{2}\right]\left[\frac{\sin(k_{0}r_{ij})}{(k_{0}r_{ij})^{2}}+\frac{\cos(k_{0}r_{ij})}{(k_{0}r_{ij})^{3}}\right]\right\} ,\label{eq:coherent_exchange_coupling}
\end{equation}
with $r_{ij}=|{{\bm r}}_{i}-{{\bm r}}_{j}|$ and $\hat{{\bm r}}_{ij}=({{\bm r}}_{i}-{{\bm r}}_{j})/r_{ij}$
being the interatomic distance and the unit vector along
their relative position, respectively. Here, we have
used the fact that the driving beam is polarized along the $y$ direction.

Furthermore, the Lindblad superoperators
$\hat{\mathcal{L}}^{(j)}$ and $\hat{\mathcal{L}}^{(ij)}$ ($i,j=1,...,N$)
in Eq.~(\ref{eq:master_equation}) describe single-atom spontaneous emission
from atom $j$ and collective spontaneous emission from atoms $i$ and $j$,
respectively, and are given by 
\begin{eqnarray}
	\hat{\mathcal{L}}^{(j)}\left[\hat{\rho}\right] & = & \Gamma\left[\hat{\sigma}_{-}^{(j)}\hat{\rho}\hat{\sigma}_{+}^{(j)}-\frac{1}{2}\left(\hat{\sigma}_{+}^{(j)}\hat{\sigma}_{-}^{(j)}\hat{\rho}+\hat{\rho}\hat{\sigma}_{+}^{(j)}\hat{\sigma}_{-}^{(j)}\right)\right],\label{eq:single_particle_dissipation}\\
	\hat{\mathcal{L}}^{(ij)}\left[\hat{\rho}\right] & = & \Gamma_{ij}\left[\hat{\sigma}_{-}^{(j)}\hat{\rho}\hat{\sigma}_{+}^{(i)}-\frac{1}{2}\left(\hat{\sigma}_{+}^{(i)}\hat{\sigma}_{-}^{(j)}\hat{\rho}+\hat{\rho}\hat{\sigma}_{+}^{(i)}\hat{\sigma}_{-}^{(j)}\right)\right].\label{eq:pairwise_dissipation}
\end{eqnarray}
Here $\Gamma$ and $\Gamma_{ij}$ are the rates of single-atom spontaneous
emission and two-atom collective spontaneous emission, respectively, and 
$\Gamma_{ij}$ can be expressed as
\begin{equation}
	\Gamma_{ij}=\frac{3\Gamma}{2}\left\{ \left[1-({\bf e}_{y}\cdot\hat{{\bm r}}_{ij})^{2}\right]\frac{\sin(k_{0}r_{ij})}{(k_{0}r_{ij})}+\left[1-3({\bf e}_{y}\cdot\hat{{\bm r}}_{ij})^{2}\right]\left[\frac{\cos(k_{0}r_{ij})}{(k_{0}r_{ij})^{2}}-\frac{\sin(k_{0}r_{ij})}{(k_{0}r_{ij})^{3}}\right]\right\}.\label{eq:collective_decay_rate}
\end{equation}
    
In our experiment, the fluorescence  is  detected by the  objective, which is  
on the $+z$ direction of the lab frame. The intensity of fluorescence propagating along this direction can be expressed in terms of the expectation
values of two-atom operators evaluated in the steady-state solution of the
master equation (\ref{eq:master_equation}). Specifically, we have
\begin{eqnarray}
	I={\cal A}\sum_{i,j=1}^{N}e^{ik_{0}\hat{{\bf e}}_{z}\cdot({\bm r}_{i}-{\bm r}_{j})}\big\langle\hat{\sigma}_{+}^{(i)}\hat{\sigma}_{-}^{(j)}\big\rangle_{\mathrm{ss}},\label{eq:intensity-total}
\end{eqnarray}
where ${\cal A}$ is a constant prefactor determined by, for example, the detector efficiency, and 
\begin{eqnarray}
	\langle(...)\rangle_{\mathrm{ss}}:={\rm Tr}[(...)\hat{\rho}_{{\rm ss}}],
\end{eqnarray}
with $\hat{\rho}_{{\rm ss}}$ being the steady-state solution of Eq.~(\ref{eq:master_equation}).
Equation~(\ref{eq:intensity-total}) can be rewritten as 
\begin{eqnarray}
	I=I_{a}+I_{b},\label{I}\label{Itot}
\end{eqnarray}
where 
\begin{eqnarray}
	I_{a}={\cal A}\sum_{i=1}^{N}\big\langle\hat{\sigma}_{ee}^{(i)}\big\rangle_{\mathrm{ss}},\hspace{1cm}I_{b}={\cal A}\sum_{i\neq j}e^{ik_{0}\hat{{\bf e}}_{z}\cdot({\bm r}_{i}-{\bm r}_{j})}\big\langle\hat{\sigma}_{+}^{(i)}\hat{\sigma}_{-}^{(j)}\big\rangle_{\mathrm{ss}},\label{eq:Ib}
\end{eqnarray}
where $\hat{\sigma}_{ee}^{(i)}=\ket{e}_{i}\!\bra{e}$ $(i=1,...,N)$
is the single-atom excited-state population operator.

\subsection{Method 1: First-Order Mean Field (Atom MF)}

We first present the first-order mean-field method (Atom MF) for calculating the fluorescence intensity
$I$ given by Eq.~(\ref{eq:intensity-total}).
To this end, we derive the equations of motion for the expectation values of the single-atom Pauli operators,
$\langle\hat\sigma_{\pm,z}^{(i)}\rangle:={\rm Tr}[\hat\sigma_{\pm,z}^{(i)}\hat\rho(t)]$,
from the master equation (\ref{eq:master_equation}). A direct calculation gives 
\begin{eqnarray}
	\frac{d}{dt}\big\langle\hat{\sigma}_{-}^{(i)}\big\rangle & = & -\frac{\Gamma}{2}\big\langle\hat{\sigma}_{-}^{(i)}\big\rangle+\frac{i\Omega_{R}}{2}e^{i\phi_{i}}\big\langle\hat{\sigma}_{z}^{(i)}\big\rangle+\sum_{j\neq i}K_{ij}\big\langle\hat{\sigma}_{z}^{(i)}\hat{\sigma}_{-}^{(j)}\big\rangle,\label{eq:sigma_minus_eom}\\
	\frac{d}{dt}\big\langle\hat{\sigma}_{+}^{(i)}\big\rangle & = & -\frac{\Gamma}{2}\big\langle\hat{\sigma}_{+}^{(i)}\big\rangle-\frac{i\Omega_{R}}{2}e^{-i\phi_{i}}\big\langle\hat{\sigma}_{z}^{(i)}\big\rangle+\sum_{j\neq i}K_{ij}^{\ast}\big\langle\hat{\sigma}_{z}^{(i)}\hat{\sigma}_{+}^{(j)}\big\rangle,\label{eq:sigma_plus_eom}\\
	\frac{d}{dt}\big\langle\hat{\sigma}_{z}^{(i)}\big\rangle & = & -\Gamma\left(1+\big\langle\hat{\sigma}_{z}^{(i)}\big\rangle\right)+i\Omega_{R}\left(e^{-i\phi_{i}}\big\langle\hat{\sigma}_{-}^{(i)}\big\rangle-e^{i\phi_{i}}\big\langle\hat{\sigma}_{+}^{(i)}\big\rangle\right)-2\sum_{j\neq i}\left[K_{ij}\big\langle\hat{\sigma}_{+}^{(i)}
	\hat{\sigma}_{-}^{(j)}\big\rangle+K_{ij}^{\ast}\big\langle\hat{\sigma}_{-}^{(i)}\hat{\sigma}_{+}^{(j)}\big\rangle\right].
	\label{eq:sigma_z_eom}
\end{eqnarray}
where 
\begin{equation}
	\phi_{i}={\bm k}_0\cdot{\bm r}_{i},\qquad K_{ij}=\frac{\Gamma_{ij}}{2}+i{\Omega_{ij}}.\label{eq:phase_coupling_definition}
\end{equation}

We then apply the first-order mean-field approximation, in which correlations between the Pauli
operators of different atoms are neglected, i.e., 
\begin{eqnarray}
	\big\langle\hat{\sigma}_{\alpha}^{(i)}\hat{\sigma}_{\beta}^{(j)}\big\rangle\simeq\big\langle\hat{\sigma}_{\alpha}^{(i)}\big\rangle\big\langle\hat{\sigma}_{\beta}^{(j)}\big\rangle,\qquad(i\neq j,\qquad\alpha,\beta=+,-,z).\label{MF}
\end{eqnarray}
We also adopt a continuum description of the atomic spatial distribution, characterized by a local number density $n(\mathbf r)$ that depends on the atom number $N$ and temperature $T$~\cite{footnote1}.

Accordingly, the expectation value $\big\langle\hat{\sigma}_{\alpha}^{(i)}\big\rangle$ ($\alpha=\pm, z$) in the above equations is replaced by a function of the atomic position, $\big\langle\hat{\sigma}_{\alpha}({\bm r})\big\rangle$. 
Under the mean-field approximation (\ref{MF}), 
we find that the steady-state solution of Eqs.
(\ref{eq:sigma_minus_eom}-\ref{eq:sigma_z_eom}) satisfies
\begin{equation}
	\big\langle\hat{\sigma}_{-}({\bm r})\big\rangle_{{\rm ss}}=-\frac{i\Gamma\Omega^{\rm(eff)}({\bm r})}{\Gamma^{2}+2|\Omega^{\rm(eff)}({\bm r})|^{2}}e^{i\phi({\bm r})},\hspace{0.5cm}
	\big\langle\hat{\sigma}_{+}({\bm r})\big\rangle_{{\rm ss}}=\big\langle\hat{\sigma}_{-}({\bm r})\big\rangle_{{\rm ss}}^{\ast},\hspace{0.5cm}
	\big\langle\hat{\sigma}_{z}({\bm r})\big\rangle_{{\rm ss}}=-\frac{\Gamma^{2}}{\Gamma^{2}+2|\Omega^{\rm(eff)}({\bm r})|^{2}},
	\label{eq:spatial-effective-steady-state}
\end{equation}
where $\Omega^{\rm(eff)}({\bm r})$ is determined by the self-consistent equation
\begin{eqnarray}
	\Omega^{\rm(eff)}({\bm r})=\Omega_{R}-i\Gamma\int
	d{\bm r}^\prime
	n({\bm r}^\prime)
	\left[2\Omega({\bm r},{\bm r}^\prime)-i\Gamma({\bm r},{\bm r}^\prime)\right]e^{i(\phi({\bm r}^\prime)-\phi({\bm r}))}\frac{\Omega^{\rm(eff)}({\bm r}^\prime)}{\Gamma^{2}+2|\Omega^{\rm(eff)}({\bm r}^\prime)|^{2}},
	\label{eq:spatial-effective-field-integral}
\end{eqnarray}
where $\phi({\bm r})={\bm k}_0\cdot {\bm r}$, and $J({\bm r},{\bm r}^\prime)$ and $\Gamma({\bm r},{\bm r}^\prime)$ are given by the right-hand sides of Eq.~(\ref{eq:coherent_exchange_coupling}) and Eq.~(\ref{eq:collective_decay_rate}), respectively, with ${\bm r}_i-{\bm r}_j$ replaced by ${\bm r}-{\bm r}^\prime$.

For convenience of the following discussions, we further define the spatially averaged value of $\Omega^{\rm(eff)}({\bm r})$, i.e.,
\begin{eqnarray}
\bar\Omega^{\rm(eff)}=\frac 1N\int d{\bm r}n({\bm r}) \Omega^{\rm(eff)}({\bm r}).\label{omegabar}
\end{eqnarray}
Notice that according to Eq.~(\ref{eq:spatial-effective-field-integral}), in the absence of 
 the dipole-dipole interaction and collective spontaneous emission, we have $\Omega^{\rm(eff)}({\bm r})=\Omega_{R}$, i.e, $\Omega^{\rm(eff)}({\bm r})$ is a ${\bm r}$-independent constant. 
Here we assume the dipole-dipole interaction and collective spontaneous emission are weak enough, so that the variation of $\Omega^{\rm(eff)}({\bm r})$ with ${\bm r}$ is much slower than those of $n({\bm r}^\prime)
	\left[2J({\bm r},{\bm r}^\prime)-i\Gamma({\bm r},{\bm r}^\prime)\right]e^{i(\phi({\bm r}^\prime)-\phi({\bm r}))}$. Under this assumption and using Eqs. (\ref{eq:spatial-effective-field-integral}, \ref{omegabar}), we find that 
$\bar\Omega^{\rm(eff)}$ approximately satisfies 
\begin{eqnarray}
	\bar\Omega^{\rm(eff)}=\Omega_R
	-\frac{i\Gamma}{N}\frac{\bar\Omega^{\rm(eff)}}
	{\Gamma^{2}+2|\bar\Omega^{\rm(eff)}|^{2}}
	\int d{\bm r}d{\bm r}^{\prime}\,n({\bm r})
	n({\bm r}^{\prime})
	\big[2\Omega({\bm r},{\bm r}^\prime)-i\Gamma({\bm r},{\bm r}^\prime)\big]e^{i(\phi({\bm r}^\prime)-\phi({\bm r}))}.\label{eq:effective-field02}
\end{eqnarray}
	
	Moreover, we make the spatially uniform effective-field approximation, i.e., approximating
$\Omega^{\rm(eff)}({\bm r})$ as $\bar\Omega^{\rm(eff)}$ in the right-hand sides of Eq.~(\ref{eq:spatial-effective-steady-state}).
Specifically, in our calculations, we first derive $\bar\Omega^{\rm(eff)}$ via solving Eq.~(\ref{eq:effective-field02}). 
Then we calculate $\big\langle\hat{\sigma}_{\pm, z}({\bm r})\big\rangle_{{\rm ss}}$
via Eq.~(\ref{eq:spatial-effective-steady-state}), with $\Omega^{\rm(eff)}({\bm r})$ being replaced by $\bar\Omega^{\rm(eff)}$.
Finally, substituting these results, together with Eq.~(\ref{MF}), into
Eqs.~(\ref{Itot}, \ref{eq:Ib}) yields the fluorescence intensity $I$.

\subsection{Method 2: Moving-Average Cluster Expansion Plus Mean Field (Cluster MF)}

The Atom MF approach described above neglects all interatomic correlations, as shown in Eq.~(\ref{MF}).
We now introduce our second approach to calculating the fluorescence intensity
$I$ given by Eq.~(\ref{eq:intensity-total}):
the moving-average cluster expansion plus mean
field (Cluster MF) method of~\cite{Agarwal2024}.
This approach can be viewed as an improvement on the mean-field method, as it approximately accounts for two-atom correlations.

We again assume that the $N$ atoms are localized at fixed positions ${\bm r}_{1},...,{\bm r}_{N}$. For a given atom $i$ ($i=1,...,N$),
we rank all other atoms $j\neq i$ according to the interaction strength
$|K_{ij}|$, where $K_{ij}$ is defined in Eq.~(\ref{eq:phase_coupling_definition}). We define the partner of atom $i$, denoted by $i^\ast$, as the atom with the largest value of $|K_{ij}|$, i.e., 
\begin{eqnarray}
	i^{\ast}=\underset{j\neq i}{\arg\max}\,|K_{ij}|.
\end{eqnarray}
We then define the cluster $C_i$ associated with atom $i$ as the two-atom set
\begin{eqnarray}
	C_i=\{{\rm atom}\ i,\ \ {\rm atom}\ i^\ast\}.
\end{eqnarray}
Thus, the cluster $C_i$ contains atom $i$ and its partner. For the $N$-atom system, this defines $N$ overlapping clusters $C_1,...,C_N$.

The density operator $\hat \rho_{C_i}$ of the cluster $C_i$, comprising the two atoms $(i,i^\ast)$, is obtained by tracing out all other
atoms from the total $N$-atom density operator $\hat \rho$:
\begin{eqnarray}
	\hat \rho_{C_i}
	= \operatorname{Tr}_{\{1,\ldots,N\}\setminus\{i,i^\ast\}}[\hat \rho].
\end{eqnarray}
Using Eq.~(\ref{eq:master_equation}), we obtain the exact dynamical equation for $\hat \rho_{C_i}$:
\begin{eqnarray}
	\frac{d\hat \rho_{C_i}}{dt}&=&
	-i\left[\hat{H}^{(i)}+\hat{H}^{(i^\ast)},\hat{\rho}_{C_i}\right]+\hat{\mathcal{L}}^{(i)}\left[\hat{\rho}_{C_i}\right]+\hat{\mathcal{L}}^{(i^\ast)}\left[\hat{\rho}_{C_i}\right]+\operatorname{Tr}_{\{1,\ldots,N\}\setminus\{i,i^\ast\}}\left\{
	-i\sum_{s\neq l}\left[\hat{H}^{(sl)},\hat{\rho}\right]+\sum_{s\neq l}\hat{\mathcal{L}}^{(sl)}\left[\hat{\rho}\right]\right\},\nonumber\\&&\hspace{13cm}(i=1,...,N).
	\label{eqrhoci}
\end{eqnarray}
Evaluating $\operatorname{Tr}_{\{1,\ldots,N\}\setminus\{i,i^\ast\}}\{...\}$ in Eq.~(\ref{eqrhoci}) requires calculating terms of the form 
\begin{eqnarray}
	\operatorname{Tr}_{\{1,\ldots,N\}\setminus\{i,i^\ast\}}\bigg[
	\hat\rho\hat\sigma_\alpha^{(a)}\hat\sigma_\beta^{(b)}\bigg],\ \ {\rm or}\ \ 
	\operatorname{Tr}_{\{1,\ldots,N\}\setminus\{i,i^\ast\}}\bigg[
	\hat\rho\hat\sigma_\beta^{(b)}\hat\sigma_\alpha^{(a)}\bigg],\ \ \ 
	(\alpha,\beta=\pm;\ a=i\ {\rm or}\ i^\ast;\ b\neq i,i^\ast).
\end{eqnarray}
We apply the cluster mean-field approximation, neglecting correlations between atoms in different clusters. Specifically, we use
\begin{eqnarray}
	\operatorname{Tr}_{\{1,\ldots,N\}\setminus\{i,i^\ast\}}\bigg[
	\hat\rho\hat\sigma_\alpha^{(a)}\hat\sigma_\beta^{(b)}\bigg]&\approx&
	\operatorname{Tr}_{\{1,\ldots,N\}\setminus\{i,i^\ast\}}\bigg[
	\hat\rho\hat\sigma_\beta^{(b)}\hat\sigma_\alpha^{(a)}\bigg]
	\approx\hat\rho_{C_i}\hat\sigma_{\alpha}^{(a)}{\rm Tr}[\hat\rho_{C_b}\hat\sigma_{\beta}^{(b)}],\\
	\nonumber\\
	&&\hspace{2.4cm}(\alpha,\beta=\pm;\ a=i\ {\rm or}\ i^\ast;\ b\neq i,i^\ast).
\end{eqnarray}
Under this approximation, Eq.~(\ref{eqrhoci}) becomes
\begin{eqnarray}
	\frac{d{\hat{\rho}}_{C_{i}}(t)}{dt}&=& -i\left[\hat{H}_{C_{i}}^{({\rm eff})}(t),\hat{\rho}_{C_{i}}\right]+\hat{\mathcal{L}}^{(i)}\left[\hat{\rho}_{C_i}\right]+\hat{\mathcal{L}}^{(i^\ast)}\left[\hat{\rho}_{C_i}\right]+\hat{\mathcal{L}}^{(i,i^\ast)}\left[\hat{\rho}_{C_i}\right]+\hat{\mathcal{L}}^{(i^\ast,i)}\left[\hat{\rho}_{C_i}\right],\qquad (i=1,\ldots,N),
	\label{eq:cluster-master}
\end{eqnarray}
where 
\begin{eqnarray}
	\hat{H}_{C_{i}}^{({\rm eff})}(t)={}\sum_{a=i,i^\ast}\left[\mathcal{F}_{a|i}(t)\hat{\sigma}_{+}^{(a)}+\mathcal{F}_{a|i}^{*}(t)\hat{\sigma}_{-}^{(a)}\right]+\Omega_{ii^\ast}\left(\hat{\sigma}_{+}^{(i)}\hat{\sigma}_{-}^{(i^\ast)}+\hat{\sigma}_{+}^{(i^\ast)}\hat{\sigma}_{-}^{(i)}\right)
	\label{eq:cluster-hamiltonian}
\end{eqnarray}
is the effective Hamiltonian of the cluster $C_i$, and
\begin{eqnarray}
	\mathcal{F}_{a|i}(t)  =\frac{\Omega_{R}}{2}e^{i\phi_{a}}-i\sum_{k\neq i,i^\ast}K_{ak}{\rm Tr}[\hat\rho_{C_k}(t)\hat\sigma_{-}^{(k)}],\hspace{0.5cm}(a=i,i^\ast)
	\label{eq:external-drive}
\end{eqnarray}
is the effective drive acting on the cluster $C_i$ (i.e., the atoms $\{i,i^\ast\}$), incorporating contributions from both the driving beam and atoms outside the cluster.

Equation~\eqref{eq:cluster-master}
constitutes a set of $N$ coupled nonlinear dynamical equations
for the density operators $\hat\rho_{C_1}(t), \hat\rho_{C_2}(t),...,\hat\rho_{C_N}(t)$ of all $N$ clusters. We numerically solve these equations with the initial conditions $\hat{\rho}_{C_{i}}(0)=\ket{g}_i\!\bra{g}\otimes \ket{g}_{i^\ast}\!\bra{g}$ $(i=1,...,N)$ to obtain the steady-state solutions
$\hat{\rho}_{C_{i}}^{\rm(ss)}$ $(i=1,...,N)$.

Finally, we calculate the fluorescence intensity by substituting the steady-state solutions
$\hat{\rho}_{C_{i}}^{\rm(ss)}$ $(i=1,...,N)$
into Eq.~\eqref{eq:Ib}, yielding
\begin{eqnarray}
 	I_{a}={\cal A}\sum_{i=1}^{N}{\rm Tr}[\hat{\rho}_{C_{i}}^{\rm(ss)}\ket{e}_{i}\!\bra{e}],
\end{eqnarray}
and
\begin{eqnarray}
 	I_{b}=2{\cal A}\sum_{i< j}\operatorname{Re}\!\left[e^{ik_{0}\hat{{\bf e}}_{z}\cdot({\bm r}_{i}-{\bm r}_{j})}\big\langle\hat{\sigma}_{+}^{(i)}\hat{\sigma}_{-}^{(j)}\big\rangle_{\mathrm{ss}}\right],
\end{eqnarray}
where
\begin{equation}
	\big\langle\hat{\sigma}_{+}^{(i)}\hat{\sigma}_{-}^{(j)}\big\rangle_{\mathrm{ss}}=\begin{cases}
		\dfrac{1}{2}\left({\rm Tr}[\hat{\rho}_{C_{i}}^{\rm(ss)}\hat{\sigma}_{+}^{(i)}\hat{\sigma}_{-}^{(j)}]+{\rm Tr}[\hat{\rho}_{C_{j}}^{\rm(ss)}\hat{\sigma}_{+}^{(i)}\hat{\sigma}_{-}^{(j)}]\right), & j=i^{\ast}\,{\rm{and}}\,i=j^{\ast},\\[2mm]
		\dfrac{1}{2}\left({\rm Tr}[\hat{\rho}_{C_{i}}^{\rm(ss)}\hat{\sigma}_{+}^{(i)}\hat{\sigma}_{-}^{(j)}]+{\rm Tr}[\hat{\rho}_{C_{i}}^{\rm(ss)}\hat{\sigma}_{+}^{(i)}]{\rm Tr}[\hat{\rho}_{C_{j}}^{\rm(ss)}\hat{\sigma}_{-}^{(j)}]\right), & j=i^{\ast}\,{\rm{but}}\,i\neq j^{\ast},\\[2mm]
		\dfrac{1}{2}\left({\rm Tr}[\hat{\rho}_{C_{j}}^{\rm(ss)}\hat{\sigma}_{+}^{(i)}\hat{\sigma}_{-}^{(j)}]+{\rm Tr}[\hat{\rho}_{C_{i}}^{\rm(ss)}\hat{\sigma}_{+}^{(i)}]{\rm Tr}[\hat{\rho}_{C_{j}}^{\rm(ss)}\hat{\sigma}_{-}^{(j)}]\right), & i=j^{\ast}\,{\rm{but}}\,j\neq i^{\ast},\\[2mm]
		{\rm Tr}[\hat{\rho}_{C_{i}}^{\rm(ss)}\hat{\sigma}_{+}^{(i)}]{\rm Tr}[\hat{\rho}_{C_{j}}^{\rm(ss)}\hat{\sigma}_{-}^{(j)}], & j\neq i^{\ast}\,{\rm{and}}\,i\neq j^{\ast}.
	\end{cases}
\end{equation}

For each calculation, we generate a sample of atomic positions $\{{\bm r}_1,...,{\bm r}_N\}$ from the correlated probability density $p({\bm r}_1,...,{\bm r}_N)={\cal Z}^{-1}\prod_{i=1}^{N}[n(\bm r_i)/N]\prod_{i<j}\theta (|{\bm r}_i-{\bm r}_j|-d)$, where $n(\bm r)$
~\cite{footnote1}
is the atomic density discussed in the above section, $d=[8\pi a_s n(\bm 0)]^{-1/2}$ with $a_s$ denoting the interatomic $s$-wave scattering length, $\theta(x)$ is the step function with $\theta(x)=1$ and $0$ for $x>0$ and $x\leq 0$, respectively, and ${\cal Z}$ is the normalization constant. 
Here, we introduce the hard-core Jastrow factor
$\prod_{i<j}\theta\!\left(|\bm{r}_i-\bm{r}_j|-d\right)$
to exclude configurations in which any two atoms are separated
by less than $d$, which is
approximately $1\%$--$6\%$ of the mean interatomic spacing.
This removes unrealistically close atom pairs that would otherwise
give rise to anomalously strong near-field dipole--dipole interactions.
For each set of parameters, we generate 10 different samples of atomic positions $\{{\bm r}_1,...,{\bm r}_N\}$ and calculate the fluorescence intensity for each sample. Our final result is the average of the ten calculated intensities.

\subsection{Theoretical Results}
\begin{figure*}[ht]
  \centering
  \includegraphics[width=\columnwidth]{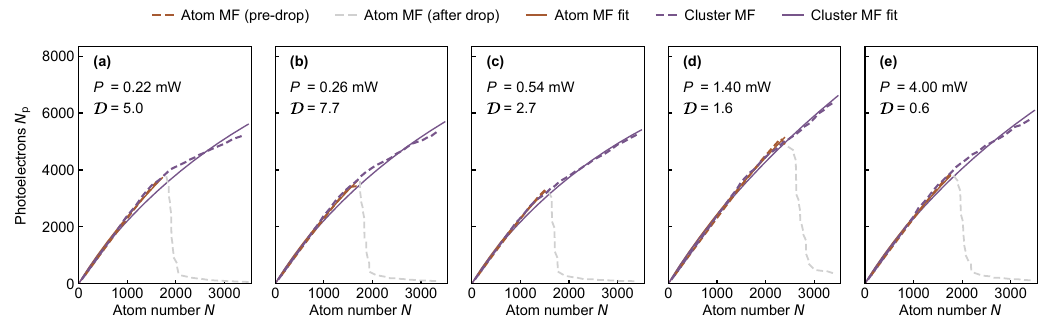}
  \caption{\label{fig:theory-power}
  \textbf{Simulated fluorescence counts for different tweezer powers.} 
  Each panel shows the calculated photoelectron number
  $N_{\mathrm p}$ as a function of the atom number $N$ for different tweezer powers at a fixed saturation parameter $s=48$. Brown and light-gray dashed lines show the pre-drop and post-drop branches of Atom MF, respectively. Purple dashed curves show Cluster MF. Solid lines are the corresponding fits. The extracted values of $\beta$ are compared with the experimental results in Fig.~\ref{fig:psd}(b) in the main text.
  }
\end{figure*}

\begin{figure}[h]
  \centering
  \includegraphics[width=\columnwidth]{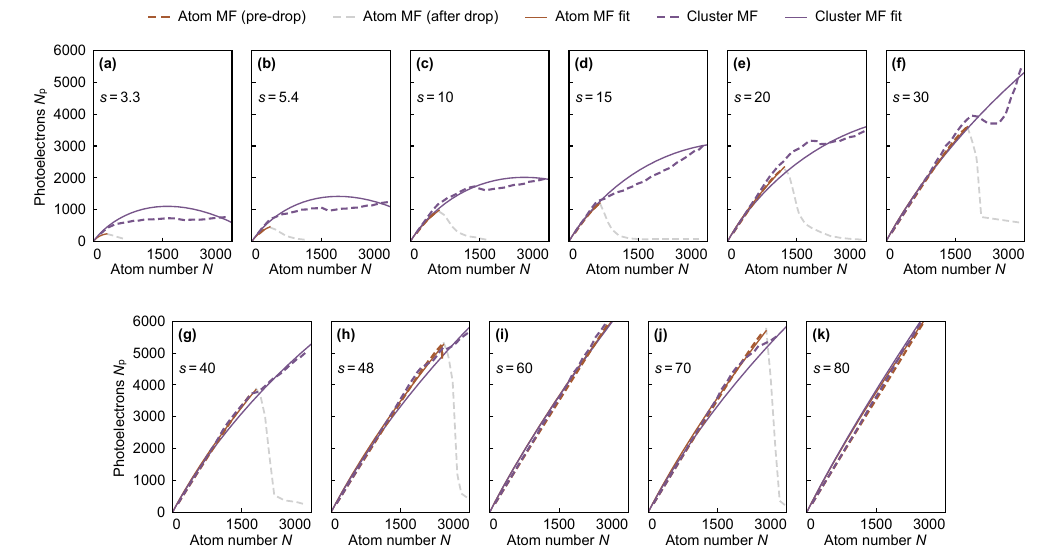}
  \caption{\textbf{Simulated fluorescence numbers for different saturation parameters $s$.} Brown and light-gray dashed lines show the pre-drop and post-drop branches of Atom MF, respectively. Purple dashed lines show Cluster. Solid lines are corresponding fits. The tweezer power is set to $1.4\,$mW and the phase-space density is $\mathcal{D}=1.4$.}
  \label{fig:theory-intensity}
\end{figure}

We compare the fluorescence responses predicted by Atom MF and Cluster MF for different tweezer powers (Fig.~\ref{fig:theory-power}) and imaging intensities (Fig.~\ref{fig:theory-intensity}).
At $s=48$, Atom MF predicts an initial increase in $N_{\mathrm p}$ with atom number, followed by a pronounced downturn that is absent from the experimental data, suggesting a breakdown of the mean-field approximation in this regime. Cluster MF instead reproduces the continued increase observed experimentally, providing a better qualitative description of the large-atom-number response. We therefore fit only the pre-drop branches of Atom MF, whereas the Cluster MF results are fitted over the full calculated range. Both fits use $N_\mathrm{p}=\alpha (\frac{s}{1+s}N-\beta N^{1.4})$. In panel~(f) of Fig.~\ref{fig:theory-intensity}, the theoretical curve obtained using Cluster MF develops an abrupt downward bend as $N$ increases to approximately $3000$. This occurs because, in our theoretical model, the atoms begin to condense in this regime, causing a rapid decrease in the interatomic spacing. This enhances the suppression of fluorescence intensity by the collective atomic effects discussed in the main text.

\end{document}